# Topp Leone Generated MBUR and Unit Truncated Lomax Generated MBUR Distributions: New Generalization of The MBUR Distribution

Iman M. Attia *

imanattiathesis1972@gmail.com ,imanattia1972@gmail.com

*Department of Mathematical Statistics, Faculty of Graduate Studies for Statistical Research, Cairo University, Egypt*

***Abstract*:** Adding new parameters to the baseline distribution using the generated family concept has been one of the most commonly used techniques in recent years. The Median-based Unit Rayleigh (MBUR) is a one-parameter unit distribution. In this paper, the author added another parameter using the Topp_Loene generated family. The new approach not used previously in the literature is to use the Lomax distribution. The author truncated the Lomax distribution to obtain the unit-truncated Lomax distribution and used it as a generator to elaborate the unit-truncated Lomax-generated MBUR distribution. The derivations of the new generalized forms are discussed. The properties of both distributions, including the quantile function and raw moments, are discussed in detail. The quantile functions can be expressed in a closed form, while the raw moments cannot be expressed in a closed form. Both distributions have bathtub-shaped, J-shaped, and increasing shape hazard rates. Real data analysis is performed to compare the fitness of both distributions.

***Keywords*:** Generated family, Median Base Unit Rayleigh, unit truncated Lomax generated MBUR, Topp Leone generated MBUR distribution.

## Introduction

The concept of generated family was introduced by Eugene et al. using the beta distribution as the generator to create the beta-generated family of distributions. The CDF of a beta-class random variable is defined as

$$G(x) = \int_0^{F(x)} b(t)\, dt$$

where $b(t)$ is the PDF of the beta random variable and $F(x)$ is the CDF of any random variable. The PDF corresponding to the beta-class, or the beta-generated family of distributions (BG) is given by

$$g(x) = \frac{1}{B(\alpha, \beta)} f(x) F^{\alpha-1}(x) \left(1 - F(x)\right)^{\beta-1}$$

Ever since the work of Eugene et al.(Eugene, Lee, and Famoye 2002), (Famoye, Lee, and Eugene 2004) , literatures covered many beta generated distributions such as beta-normal (Gupta and Nadarajah 2005), beta-Gumbel (Nadarajah and Kotz 2004), beta-Frechet (Barreto-Souza, Cordeiro, and Simas 2011), beta-exponential (Nadarajah and Kotz 2006), beta Weibull (Lee, Famoye, and Olumolade 2007), ,beta-gamma (Kong, Lee, and Sepanski 2007), beta-Pareto (Akinsete, Famoye, and Lee 2008), beta-generalized logistic of type IV (de Morais AL 2099), beta generalized exponential (Barreto-Souza, Santos, and Cordeiro 2010), beta generalized half normal (Pescim et al. 2010), beta-Dagum (Domma and Condino 2013), beta modified Weibull (Silva, Ortega, and Cordeiro 2010), beta–Laplace (Cordeiro and Lemonte 2011a), beta-Birnbaum-Saunders (Cordeiro and Lemonte 2011b), beta-burr-XII (Paranaíba et al. 2011), beta-exponentiated Weibull (Cordeiro et al. 2013), beta-generated Pareto (Mahmoudi 2011), beta-Cauchy (Alshawarbeh, Famoye, and Lee 2013), beta-exponentiated –Pareto (Zea et al. 2012), beta-extended Weibull (Cordeiro, Silva, and Ortega 2012), beta-slash (Genç 2013), beta-log-logistic (Lemonte 2014), beta generalized logistic (Morais, Cordeiro, and Cysneiros 2013).

The beta-generated technique can be certainly spread out by substituting the beta distribution with any other distribution defined on a finite support $[a, b]$. For example, generalized forms of the beta distribution such as the generalized three-parameter beta distributions, or the Johnson family of bounded distributions $S_b$ can be used as generator by normalizing the support to $[0,1]$, (Lee, Famoye, and Alzaatreh 2013). Replacing the beta distribution with Kumaraswamy yields the Kumaraswamy generated family of distributions. So the kumaraswamy generated family is given by

$$g(x) = \alpha\beta f(x)F^{\alpha-1}(x)\left(1 - F^{\alpha}(x)\right)^{\beta-1}$$

The Kumaraswamy generated family of distributions (Kw-G) reviewed in literature include Kw-normal (Cordeiro and de Castro 2011), Kw-gamma (Cordeiro and de Castro 2011), Kw-inverse Guassian (Cordeiro and de Castro 2011), Kw-Weibull (Cordeiro, Ortega, and Nadarajah 2010), Kw-generalized-gamma (de Pascoa, Ortega, and Cordeiro 2011), Kw-generalized half normal (Cordeiro, Pescim, and Ortega 2021), Kw-Pareto (Pereira et al. 2012), Kw-Gumbel (Cordeiro, Nadarajah, and Ortega 2012), Kw-Burr XII (Paranaíba et al. 2013), Kw-log-logistic (De Santana et al. 2012).

This paper is structured as follows: in Section 1, the author discusses the Topp-Leone generated MBUR distribution with extensive elaboration of the PDF, CDF, quantile functions, hazard function, and raw moments. In section 2, the author explains the derivation of the unit-truncated Lomax-generated MBUR distribution and its PDF, CDF, quantile, hazard function, and raw moments. In Section 3, the author used real data analysis to compare the fitness of the MBUR, the Topp Leone-generated MBUR, and the unit-truncated Lomax-generated MBUR, to assess the benefit of adding more parameters to the parent distribution (MBUR). In Section 4, the author comprehends the conclusion and future work.

# Section 1: Topp Leone generated MBUR:

## 1.1 Methodology and Derivation of the distribution

The Topp Leone distribution has the following PDF, CDF and quantile function

$$tl_T(t) = 2\theta(t)^{\theta-1}\,(2-t)^{\theta-1}(1-t)\,,\ \ 0 < t < 1 \ \ \& \ \ \theta > 0$$

$$F_T(t) = t^{\theta}(2-t)^{\theta}$$

$$Q(u;\theta) = 1 - \left(1 - u^{\frac{1}{\theta}}\right)^{0.5}$$

The Median Based Unit Rayleigh has the following PDF, CDF, and quantile function

$$f_Y(y) = \frac{6}{\alpha^2}(y)^{\frac{2}{\alpha^2}-1}\left(1-(y)^{\frac{1}{\alpha^2}}\right), \qquad 0 < y < 1 \ \ \& \ \alpha > 0$$

$$F_Y(y) = 3(y)^{\frac{2}{\alpha^2}} - 2(y)^{\frac{3}{\alpha^2}}$$

$$y = \left\{-.5\left(cos\left[\frac{cos^{-1}(1-2u)}{3}\right] - \sqrt{3}\,sin\left[\frac{cos^{-1}(1-2u)}{3}\right]\right) + .5\right\}^{\alpha^2}$$

Applying the concept of generated family using the Topp Leone distribution as the generator and the MBUR distribution as the baseline distribution, the new Topp Leone generated MBUR distribution has the following CDF, and PDF

$\int_0^{F(y)} tl(t)dt = TL\big(F_Y(y)\big)$ differentiating this CDF yields $g_{Y_g}(y) = tl\big(F_Y(y)\big)f_Y(y)$

Thus the PDF and CDF of the new distribution is respectively given by:

$$g_{Y_g}(y) = 2\theta\big(F_Y(y)\big)^{\theta-1}\,\big(2-F_Y(y)\big)^{\theta-1}\big(1-F_Y(y)\big)\,\left[\frac{6}{\alpha^2}(y)^{\frac{2}{\alpha^2}-1}\left(1-(y)^{\frac{1}{\alpha^2}}\right)\right]$$

$$g_{Y_g}(y) = \frac{12\theta}{\alpha^2}(2)^{\theta-1}\,(3)^{\theta-1}\,(y)^{\frac{2\theta}{\alpha^2}-1}\left(1-(y)^{\frac{1}{\alpha^2}}\right)\left(1-\frac{2}{3}(y)^{\frac{1}{\alpha^2}}\right)^{\theta-1}\left(1-\frac{3}{2}(y)^{\frac{2}{\alpha^2}}\left[1-\frac{2}{3}(y)^{\frac{1}{\alpha^2}}\right]\right)^{\theta-1}$$

$$\left(1-3(y)^{\frac{2}{\alpha^2}}\left[1-\frac{2}{3}(y)^{\frac{1}{\alpha^2}}\right]\right)$$

$$G_{Y_g}(y) = \left[3(y)^{\frac{2}{\alpha^2}} - 2(y)^{\frac{3}{\alpha^2}}\right]^{\theta}\left[2 - 3(y)^{\frac{2}{\alpha^2}} + 2(y)^{\frac{3}{\alpha^2}}\right]^{\theta}$$

## 1.2 properties of the distribution

### 1.2.1 The hazard function

**Proposition:** the hazard rate can be obtained by: $hr = \frac{f(y)}{1-F(y)} =$

$$= \frac{\frac{12\theta}{\alpha^2}(2)^{\theta-1}\,(3)^{\theta-1}\,(y)^{\frac{2\theta}{\alpha^2}-1}\left(1-(y)^{\frac{1}{\alpha^2}}\right)\left(1-\frac{2}{3}(y)^{\frac{1}{\alpha^2}}\right)^{\theta-1}\left(1-\frac{3}{2}(y)^{\frac{2}{\alpha^2}}\left[1-\frac{2}{3}(y)^{\frac{1}{\alpha^2}}\right]\right)^{\theta-1}\left(1-3(y)^{\frac{2}{\alpha^2}}\left[1-\frac{2}{3}(y)^{\frac{1}{\alpha^2}}\right]\right)}{1-\left\{\left[3(y)^{\frac{2}{\alpha^2}}-2(y)^{\frac{3}{\alpha^2}}\right]^{\theta}\left[2-3(y)^{\frac{2}{\alpha^2}}+2(y)^{\frac{3}{\alpha^2}}\right]^{\theta}\right\}}$$

### 1.2.2 The quantile function

**Theorem:** the quantile can be expressed as:

$$\boldsymbol{y}_{\boldsymbol{y}_g} = \left\{ -.5 \left( \cos\left[ \frac{\cos^{-1}\left(1 - 2\left[\mathbf{1} - \left(\mathbf{1} - \boldsymbol{u}^{\frac{\mathbf{1}}{\boldsymbol{\theta}}}\right)^{\mathbf{0.5}}\right]\right)}{3} \right] - \sqrt{3} \sin\left[ \frac{\cos^{-1}\left(1 - 2\left[\mathbf{1} - \left(\mathbf{1} - \boldsymbol{u}^{\frac{\mathbf{1}}{\boldsymbol{\theta}}}\right)^{\mathbf{0.5}}\right]\right)}{3} \right] \right) + .5 \right\}^{\alpha^2}$$

**Proof:** the CDF of the Topp-Leone generated MBUR distribution is given by

$\int_0^{F(y)} tl(t)dt = TL\left(F_Y(y)\right)$ so $u = TL\left(F_Y(y)\right)$

Taking the inverse of both sides gives $TL^{-1}(u) = TL^{-1}\left(TL\left(F_Y(y)\right)\right)$ .This leads to

$TL^{-1}(u) = F_Y(y)$ . Taking the inverse once again of both sides yields $F_Y^{-1}[TL^{-1}(u)] = F_Y^{-1}\left(F_Y(y)\right)$ .Finally the quantile of the new distribution can be obtained by applying the following inverses subsequently yielding $y = \left(F_Y^{-1}\left((TL)^{-1}(u)\right)\right)$.

**Step 1**: get the inverse of the Topp-Leone which is:

$$TL^{-1}(u) = \left[1 - \left(1 - u^{\frac{1}{\theta}}\right)^{0.5}\right]$$

**Step 2**: substitute this inverse in the inverse of the MBUR, $F_Y^{-1}\left(TL^{-1}(u)\right) =$

$$y_{y_g} = \left\{ -.5 \left( \cos\left[ \frac{\cos^{-1}\left(1 - 2\left[1 - \left(1 - u^{\frac{1}{\theta}}\right)^{0.5}\right]\right)}{3} \right] - \sqrt{3} \sin\left[ \frac{\cos^{-1}\left(1 - 2\left[1 - \left(1 - u^{\frac{1}{\theta}}\right)^{0.5}\right]\right)}{3} \right] \right) + .5 \right\}^{\alpha^2}$$

### 1.2.3 The raw moments

**Theorem**: the $r^{th}$ raw moment is given by:

$$E(y^r) = \left(w_{m,p,q}\right) \ (\alpha^2) \left\{ \frac{1}{u + r\alpha^2} - \frac{1}{u + r\alpha^2 + 1} - \frac{3}{u + r\alpha^2 + 2} + \frac{5}{u + r\alpha^2 + 3} - \frac{2}{u + r\alpha^2 + 4} \right\}$$

**Proof:**

The PDF can be rewritten in a linear series expansion:

$$g_{Y_g}(y) = \frac{12\theta}{\alpha^2} (2)^{\theta-1} \ (3)^{\theta-1} \ (y)^{\frac{2\theta}{\alpha^2}-1} \left(1 - (y)^{\frac{1}{\alpha^2}}\right) \left(1 - \frac{2}{3}(y)^{\frac{1}{\alpha^2}}\right)^{\theta-1} \left(1 - \frac{3}{2}(y)^{\frac{2}{\alpha^2}}\left[1 - \frac{2}{3}(y)^{\frac{1}{\alpha^2}}\right]\right)^{\theta-1}$$

$$\left(1 - 3(y)^{\frac{2}{\alpha^2}}\left[1 - \frac{2}{3}(y)^{\frac{1}{\alpha^2}}\right]\right)$$

Using the generalized binomial expansion for the terms raised to powers

$$\left(1 - \frac{2}{3}(y)^{\frac{1}{\alpha^2}}\right)^{\theta-1} = \sum_{m=0}^{\infty} (-1)^m \ \binom{\theta-1}{m} \ \left[\frac{2}{3}(y)^{\frac{1}{\alpha^2}}\right]^m = \sum_{m=0}^{\infty} (-1)^m \ \binom{\theta-1}{m} \ \left(\frac{2}{3}\right)^m (y)^{\frac{m}{\alpha^2}}$$

$$\left(1-\frac{3}{2}(y)^{\frac{2}{\alpha^2}}\left[1-\frac{2}{3}(y)^{\frac{1}{\alpha^2}}\right]\right)^{\theta-1} = \sum_{p=0}^{\infty}(-1)^p\binom{\theta-1}{p}\left(\frac{3}{2}(y)^{\frac{2}{\alpha^2}}\left[1-\frac{2}{3}(y)^{\frac{1}{\alpha^2}}\right]\right)^p$$

$$\sum_{p=0}^{\infty}(-1)^p\binom{\theta-1}{p}\left(\frac{3}{2}\right)^p (y)^{\frac{2p}{\alpha^2}}\left[1-\frac{2}{3}(y)^{\frac{1}{\alpha^2}}\right]^p$$

$$= \sum_{p=0}^{\infty}(-1)^p\binom{\theta-1}{p}\left(\frac{3}{2}\right)^p (y)^{\frac{2p}{\alpha^2}}\sum_{q=0}^{\infty}(-1)^q\binom{p}{q}\left(\frac{2}{3}\right)^q (y)^{\frac{q}{\alpha^2}}$$

$$= \sum_{p=0}^{\infty}\sum_{q=0}^{\infty}(-1)^{p+q}\binom{\theta-1}{p}\binom{p}{q}(2)^{q-p}(3)^{p-q}(y)^{\frac{2p+q}{\alpha^2}}$$

The terms not raised to power are expanded as:

$$\left(1-(y)^{\frac{1}{\alpha^2}}\right)\left(1-3(y)^{\frac{2}{\alpha^2}}\left[1-\frac{2}{3}(y)^{\frac{1}{\alpha^2}}\right]\right) = \left(1-(y)^{\frac{1}{\alpha^2}}\right)\left(1-3(y)^{\frac{2}{\alpha^2}}+2(y)^{\frac{3}{\alpha^2}}\right)$$

$$= 1-3(y)^{\frac{2}{\alpha^2}}+2(y)^{\frac{3}{\alpha^2}}-(y)^{\frac{1}{\alpha^2}}+3(y)^{\frac{3}{\alpha^2}}-2(y)^{\frac{4}{\alpha^2}}$$

$$= \left[1-(y)^{\frac{1}{\alpha^2}}-3(y)^{\frac{2}{\alpha^2}}+5(y)^{\frac{3}{\alpha^2}}-2(y)^{\frac{4}{\alpha^2}}\right]$$

Substitute these expansions back into the PDF and rearrange the terms:

$$(2)^{\theta-1}\,(3)^{\theta-1}\,(y)^{\frac{2\theta}{\alpha^2}-1}\sum_{m=0}^{\infty}(-1)^m\binom{\theta-1}{m}\left(\frac{2}{3}\right)^m (y)^{\frac{m}{\alpha^2}}\sum_{p=0}^{\infty}\sum_{q=0}^{\infty}(-1)^{p+q}\binom{\theta-1}{p}\binom{p}{q}(2)^{q-p}(3)^{p-q}(y)^{\frac{2p+q}{\alpha^2}}$$

$$= \sum_{m=0}^{\infty}\sum_{p=0}^{\infty}\sum_{q=0}^{\infty}(-1)^{m+p+q}\binom{\theta-1}{m}\binom{\theta-1}{p}\binom{p}{q}(2)^{\theta-1+m+q-p}(3)^{\theta-1+p-q-m}(y)^{\frac{2p+q+m+2\theta}{\alpha^2}-1}$$

$$*\left[1-(y)^{\frac{1}{\alpha^2}}-3(y)^{\frac{2}{\alpha^2}}+5(y)^{\frac{3}{\alpha^2}}-2(y)^{\frac{4}{\alpha^2}}\right]$$

Let us call the following quantity

$$w_{m,p,q} = \frac{12\theta}{\alpha^2}\sum_{m=0}^{\infty}\sum_{p=0}^{\infty}\sum_{q=0}^{\infty}(-1)^{m+p+q}\binom{\theta-1}{m}\binom{\theta-1}{p}\binom{p}{q}(2)^{\theta-1+m+q-p}(3)^{\theta-1+p-q-m}$$

So $g_{Y_g}(y) = w_{m,p,q}\,(y)^{\frac{2p+q+m+2\theta}{\alpha^2}-1}\left[1-(y)^{\frac{1}{\alpha^2}}-3(y)^{\frac{2}{\alpha^2}}+5(y)^{\frac{3}{\alpha^2}}-2(y)^{\frac{4}{\alpha^2}}\right]$

$$\begin{aligned} g_{Y_g}(y) = w_{m,p,q}\,&\left\{(y)^{\frac{2p+q+m+2\theta}{\alpha^2}-1}-(y)^{\frac{2p+q+m+2\theta+1}{\alpha^2}-1}-3(y)^{\frac{2p+q+m+2\theta+2}{\alpha^2}-1}\right. \\ &\left.+5(y)^{\frac{2p+q+m+2\theta+3}{\alpha^2}-1}-2\,(y)^{\frac{2p+q+m+2\theta+4}{\alpha^2}-1}\right\} \end{aligned}$$

By definition : $E(y^r) = \int_0^1 y^r g_{Y_g}(y)\,dy$

$$\begin{aligned} E(y^r) = w_{m,p,q}\,&\left\{\left\{\frac{(y)^{\frac{2p+q+m+2\theta+r\alpha^2}{\alpha^2}}}{\frac{2p+q+m+2\theta+r\alpha^2}{\alpha^2}}-\frac{(y)^{\frac{2p+q+m+2\theta+r\alpha^2+1}{\alpha^2}}}{\frac{2p+q+m+2\theta+r\alpha^2+1}{\alpha^2}}-\frac{3(y)^{\frac{2p+q+m+2\theta+r\alpha^2+2}{\alpha^2}}}{\frac{2p+q+m+2\theta+r\alpha^2+2}{\alpha^2}}\right.\right. \\ &\left.\left.\left.+\frac{5(y)^{\frac{2p+q+m+2\theta+r\alpha^2+3}{\alpha^2}}}{\frac{2p+q+m+2\theta+r\alpha^2+3}{\alpha^2}}-\frac{2(y)^{\frac{2p+q+m+2\theta+r\alpha^2+4}{\alpha^2}}}{\frac{2p+q+m+2\theta+r\alpha^2+4}{\alpha^2}}\right\}\right\}\right|_0^1 \end{aligned}$$

$$E(y^r) = w_{m,p,q} \left\{ \left\{ \frac{\alpha^2}{2p+q+m+2\theta+r\alpha^2} - \frac{\alpha^2}{2p+q+m+2\theta+r\alpha^2+1} - \frac{3\alpha^2}{2p+q+m+2\theta+r\alpha^2+2} + \frac{5\alpha^2}{2p+q+m+2\theta+r\alpha^2+3} - \frac{2\alpha^2}{2p+q+m+2\theta+r\alpha^2+4} \right\} \right\} \Bigg|_0^1$$

Let us call: $2p + q + m + 2\theta = u$

$$E(y^r) = \left(w_{m,p,q}\right) (\alpha^2) \left\{ \frac{1}{u+r\alpha^2} - \frac{1}{u+r\alpha^2+1} - \frac{3}{u+r\alpha^2+2} + \frac{5}{u+r\alpha^2+3} - \frac{2}{u+r\alpha^2+4} \right\}$$

Figures (1-3) show the PDF, CDF, and hazard functions.

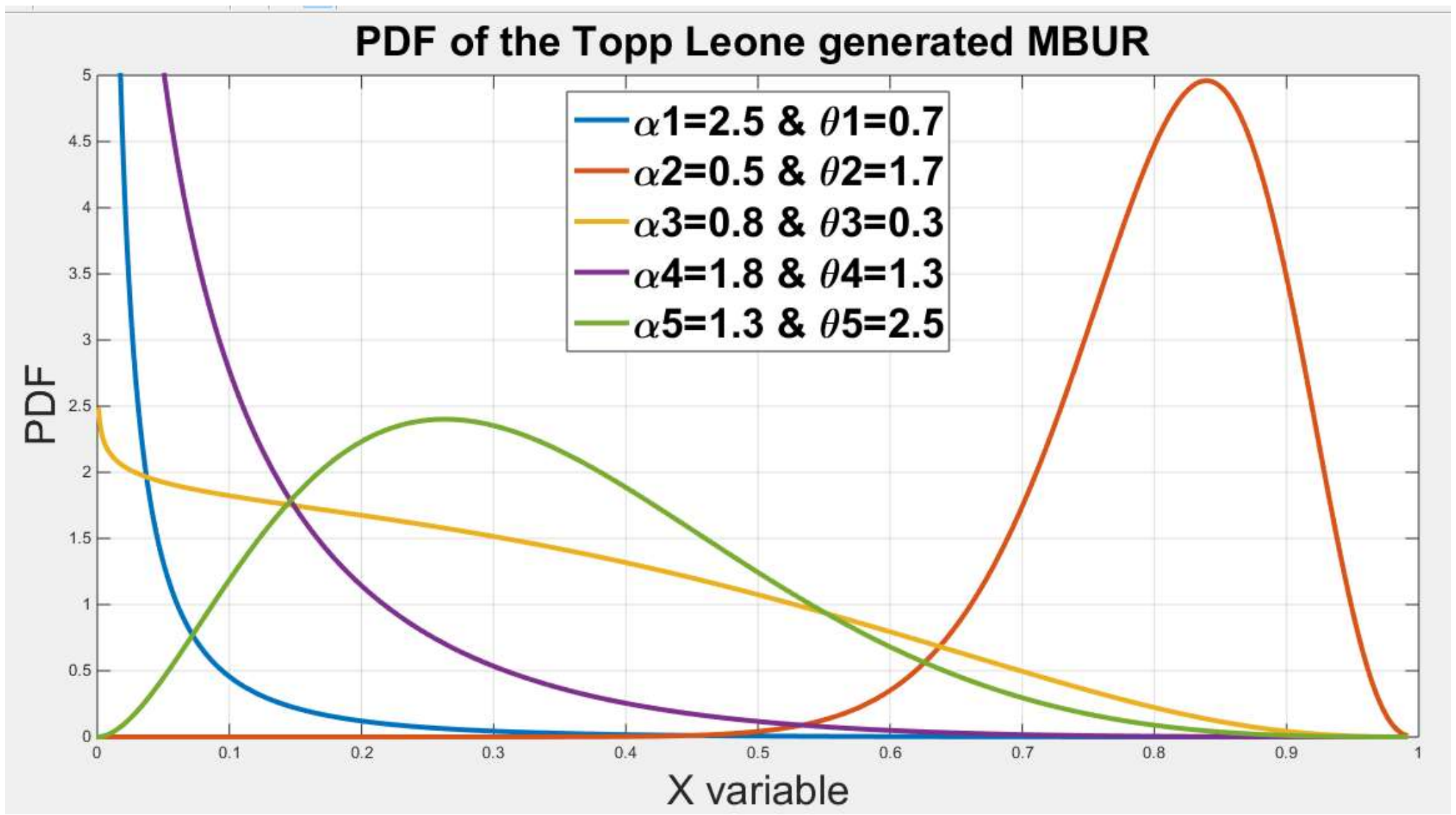

Fig.1 shows the PDF of the Topp Leone generated MBUR. The pdf shapes can be right skewed, left skewed, and decreasing.

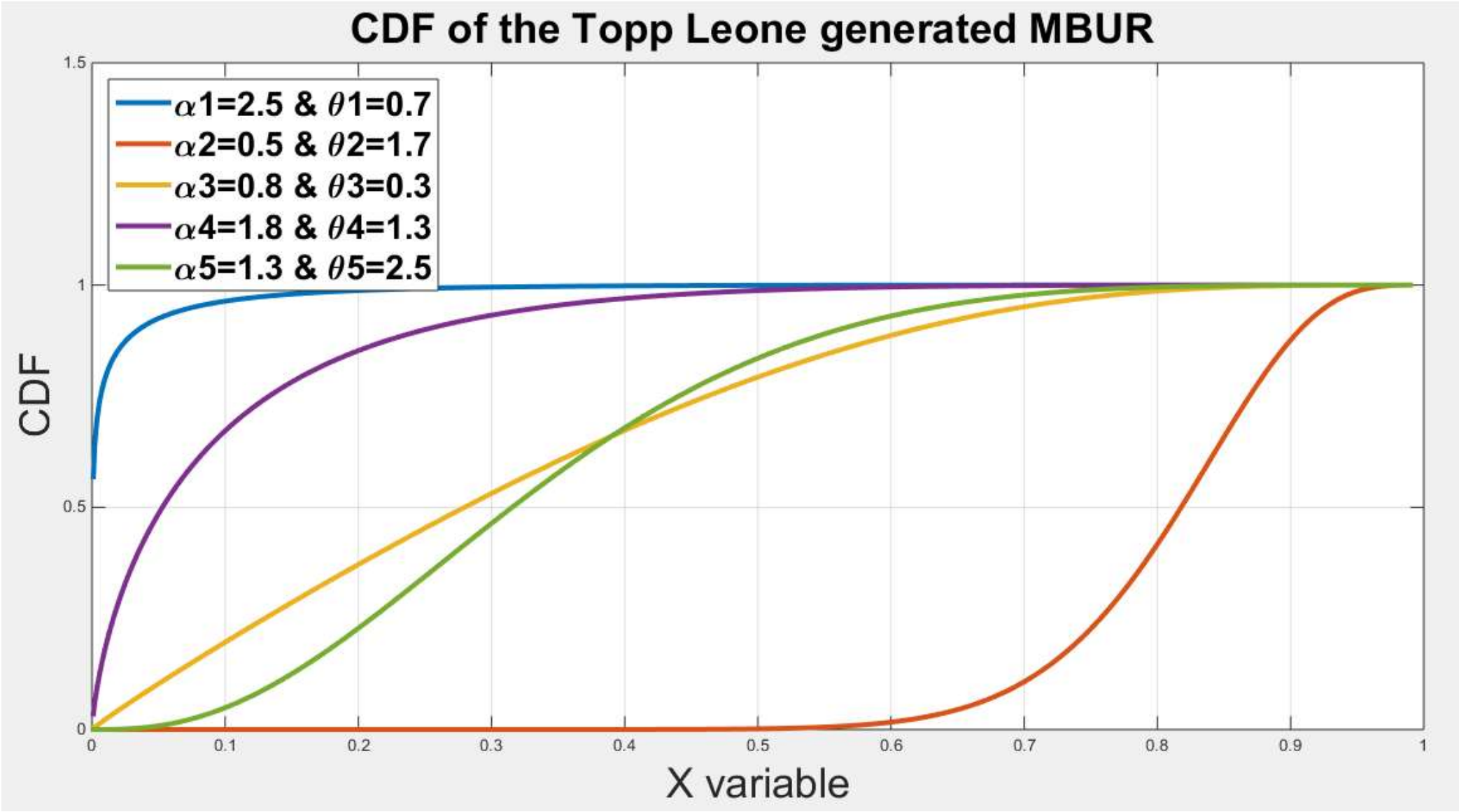

Fig. 2 shows the CDF of the Topp Leone generated MBUR.

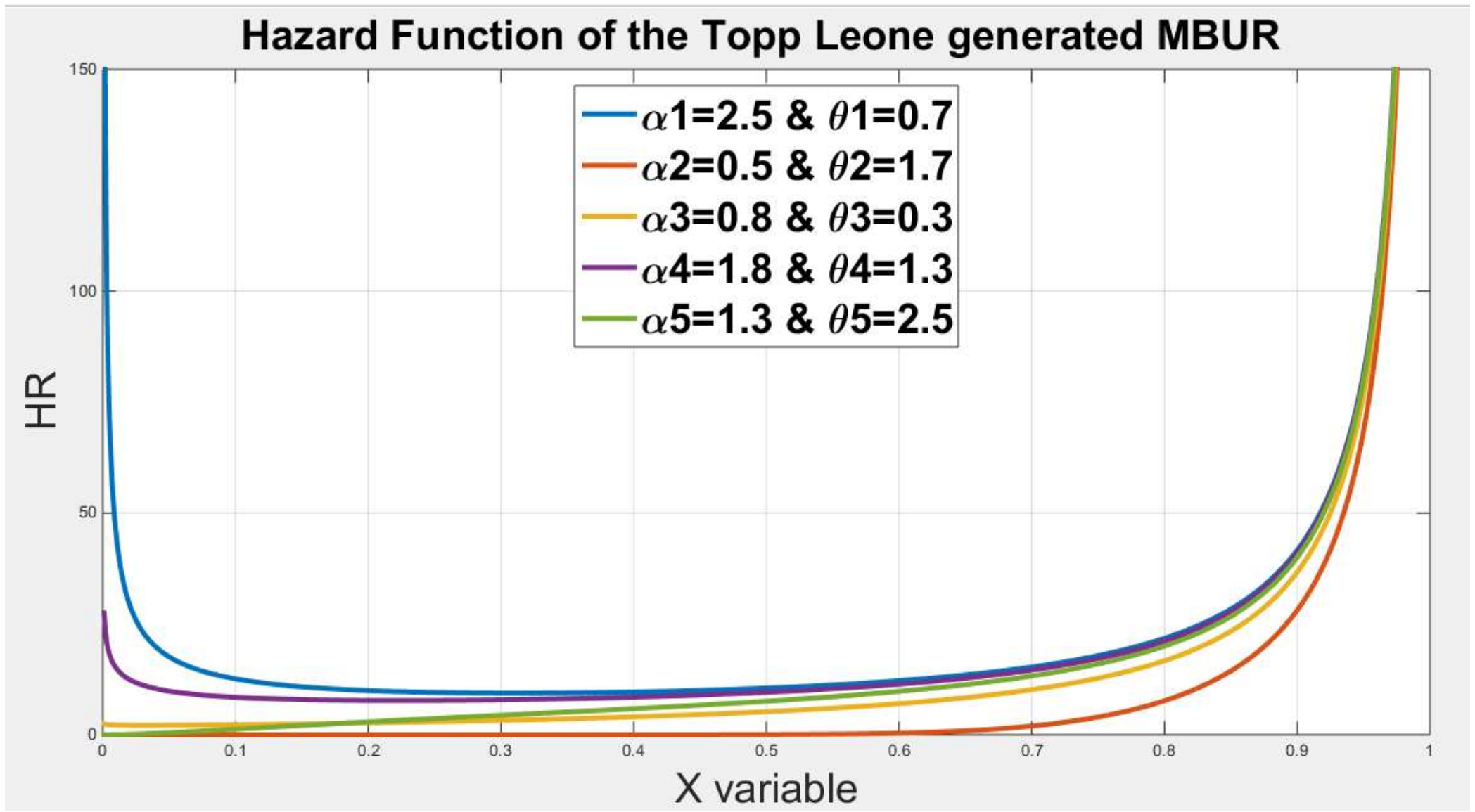

Fig. 3 shows the Hazard Rate of the Topp Leone generated MBUR distribution. The shapes can be bathtub, J shape and increasing.

# Section 2: The Unit Truncated Lomax Generated MBUR

## 2.1 Methodology and derivation of the distribution

To use the concept of generating family as a tool for generalizing a unit distribution, the unbounded continuous distribution defined on the interval $[0, \infty)$ like the Lomax , should be truncated. That is to mean integrating the Lomax distribution on the unit interval as will be illustrated below. To the best of the author knowledge, the Lomax had not been used previously. The Lomax distribution has the following PDF, CDF and quantile function, with the shape $(\psi)$ and the scale $(\lambda)$ parameters:

$$f_{T_Lomax}(t) = \frac{\psi}{\lambda} \left(1 + \frac{t}{\lambda}\right)^{-(\psi+1)}, \qquad t > 0 \;\&\; \lambda > 0 \;\&\; \psi > 0$$

$$F_{T_Lomax}(t) = 1 - \left[1 + \frac{t}{\lambda}\right]^{-\psi}$$

$$Q_{T_Lomax}(u; \psi, \lambda) = \lambda \left[(1 - u)^{\frac{-1}{\psi}} - 1\right]$$

**Proposition**: the unit truncated Lomax (U_Trunc_Lomax) has the following PDF, CDF and Quantile functions:

$$f_{\mathrm{U_Trunc_Lomax}}(t) = \left[\frac{(1 + \lambda)^{\psi}}{(1 + \lambda)^{\psi} - \lambda^{\psi}}\right] \left[\frac{\psi}{\lambda} \left(1 + \frac{t}{\lambda}\right)^{-(\psi+1)}\right]$$

$$F_{\mathrm{U_Trunc_Lomax}}(t) = \left[\frac{(1 + \lambda)^{\psi}}{(1 + \lambda)^{\psi} - \lambda^{\psi}}\right] \left[1 - \left[1 + \frac{t}{\lambda}\right]^{-\psi}\right]$$

$$Q_{\text{U_Trunc_Lomax}}(u;\lambda,\psi) = \; t = \lambda\left[\left(1-\frac{u}{c}\right)^{\frac{-1}{\psi}}-1\right]$$

**Proof**: the first step is to the integrate the PDF on unit interval to obtain the constant of proportionality.

$$\int_0^1 \frac{\psi}{\lambda}\;\left(1+\frac{t}{\lambda}\right)^{-(\psi+1)} dt = 1-\left[1+\frac{1}{\lambda}\right]^{-\psi}$$

The second step is to divide the PDF by this constant of proportionality to obtain the pdf of the Unit Truncated Lomax (U_Trunc_Lomax):

$$f_{\text{U_Trunc_Lomax}}(t) = \frac{\left[\frac{\psi}{\lambda}\;\left(1+\frac{t}{\lambda}\right)^{-(\psi+1)}\right]}{1-\left[1+\frac{1}{\lambda}\right]^{-\psi}}$$

After some algebraic rearrangement; the PDF and CDF can respectively be expressed as

$$f_{\text{U_Trunc_Lomax}}(t) = \left[\frac{(1+\lambda)^{\psi}}{(1+\lambda)^{\psi}-\lambda^{\psi}}\right]\left[\frac{\psi}{\lambda}\;\left(1+\frac{t}{\lambda}\right)^{-(\psi+1)}\right]$$

$$F_{\text{U_Trunc_Lomax}}(t) = \left[\frac{(1+\lambda)^{\psi}}{(1+\lambda)^{\psi}-\lambda^{\psi}}\right]\left[1-\left[1+\frac{t}{\lambda}\right]^{-\psi}\right]$$

The quantile can be obtained by inverting the CDF, let it be $(u)$:

$$u = \left[\frac{(1+\lambda)^{\psi}}{(1+\lambda)^{\psi}-\lambda^{\psi}}\right]\left[1-\left[1+\frac{t}{\lambda}\right]^{-\psi}\right] \quad , \quad \text{Let } \; c = \left[\frac{(1+\lambda)^{\psi}}{(1+\lambda)^{\psi}-\lambda^{\psi}}\right]$$

$$Q_{\text{U_Trunc_Lomax}}(u;\lambda,\psi) = \; t = \lambda\left[\left(1-\frac{u}{c}\right)^{\frac{-1}{\psi}}-1\right]$$

The new unit truncated Lomax generated MBUR has the following CDF and PDF respectively:

$\int_0^{F(y)} f_{\text{U_Trunc_Lomax}}(t)dt = F_{\text{U_Trunc_Lomax}}\left(F_Y(y)\right)$ differentiating this CDF yields $g_{Y_g}(y) = f_{\text{U_Trunc_Lomax}}\left(F_Y(y)\right)f_Y(y)$

$$g_{Y_g}(y) = \left[\frac{(1+\lambda)^{\psi}}{(1+\lambda)^{\psi}-\lambda^{\psi}}\right]\left[\frac{\psi}{\lambda}\;\left(1+\frac{3(y)^{\frac{2}{\alpha^2}}-2(y)^{\frac{3}{\alpha^2}}}{\lambda}\right)^{-(\psi+1)}\right]\left[\frac{6}{\alpha^2}(y)^{\frac{2}{\alpha^2}-1}\left(1-(y)^{\frac{1}{\alpha^2}}\right)\right]$$

$$g_{Y_g}(y) = \left[\frac{(1+\lambda)^{\psi}}{(1+\lambda)^{\psi}-\lambda^{\psi}}\right]\left[\left(\frac{\psi}{\lambda}\right)\;\frac{\left(\lambda+3(y)^{\frac{2}{\alpha^2}}-2(y)^{\frac{3}{\alpha^2}}\right)^{-(\psi+1)}}{\lambda^{-(\psi+1)}}\right]\left[\frac{6}{\alpha^2}(y)^{\frac{2}{\alpha^2}-1}\left(1-(y)^{\frac{1}{\alpha^2}}\right)\right]$$

Factoring out the $\lambda$

$$g_{Y_g}(y) = \left[\frac{(1+\lambda)^{\psi}}{(1+\lambda)^{\psi}-\lambda^{\psi}}\right]\left[\left(\frac{\psi}{\lambda}\right)\ \frac{(\lambda)^{-(\psi+1)}\left(1+\frac{3}{\lambda}(y)^{\frac{2}{\alpha^2}}-\frac{2}{\lambda}(y)^{\frac{3}{\alpha^2}}\right)^{-(\psi+1)}}{\lambda^{-(\psi+1)}}\right]\left[\frac{6}{\alpha^2}(y)^{\frac{2}{\alpha^2}-1}\left(1-(y)^{\frac{1}{\alpha^2}}\right)\right]$$

$$g_{Y_g}(y) = \left[\frac{(1+\lambda)^{\psi}}{(1+\lambda)^{\psi}-\lambda^{\psi}}\right]\left[\left(\frac{\psi}{\lambda}\right)\ \left(1+\frac{3}{\lambda}(y)^{\frac{2}{\alpha^2}}-\frac{2}{\lambda}(y)^{\frac{3}{\alpha^2}}\right)^{-(\psi+1)}\right]\left[\frac{6}{\alpha^2}(y)^{\frac{2}{\alpha^2}-1}\left(1-(y)^{\frac{1}{\alpha^2}}\right)\right]$$

The CDF for the new generated distribution is

$$G_{Y_g}(y) = \left[\frac{(1+\lambda)^{\psi}}{(1+\lambda)^{\psi}-\lambda^{\psi}}\right]\left\{1-\left[1+\frac{3(y)^{\frac{2}{\alpha^2}}-2(y)^{\frac{3}{\alpha^2}}}{\lambda}\right]^{-\psi}\right\}$$

## 2.2 Properties of the distribution

### 2.2.1 The hazard function

The hazard function is defined as $hr = \frac{f(y)}{1-F(y)}$

$$\frac{f(y)}{1-F(y)} = \frac{\left[\frac{(1+\lambda)^{\psi}}{(1+\lambda)^{\psi}-\lambda^{\psi}}\right]\left[\left(\frac{\psi}{\lambda}\right)\ \left(1+\frac{3}{\lambda}(y)^{\frac{2}{\alpha^2}}-\frac{2}{\lambda}(y)^{\frac{3}{\alpha^2}}\right)^{-(\psi+1)}\right]\left[\frac{6}{\alpha^2}(y)^{\frac{2}{\alpha^2}-1}\left(1-(y)^{\frac{1}{\alpha^2}}\right)\right]}{1-\left\{\left[\frac{(1+\lambda)^{\psi}}{(1+\lambda)^{\psi}-\lambda^{\psi}}\right]\left(1-\left[1+\frac{3(y)^{\frac{2}{\alpha^2}}-2(y)^{\frac{3}{\alpha^2}}}{\lambda}\right]^{-\psi}\right)\right\}}$$

### 2.2.2 The quantile function

**Theorem:** the quantile can be expressed as:

$$\boldsymbol{y}_{\boldsymbol{y}_g} = \left\{-.5\left(cos\left[\frac{cos^{-1}\left(1-2\lambda\left[\left(\mathbf{1}-\frac{\boldsymbol{u}}{\boldsymbol{c}}\right)^{\frac{\mathbf{-1}}{\boldsymbol{\psi}}}-\mathbf{1}\right]\right)}{3}\right]-\sqrt{3}\,sin\left[\frac{cos^{-1}\left(1-2\lambda\left[\left(\mathbf{1}-\frac{\boldsymbol{u}}{\boldsymbol{c}}\right)^{\frac{\mathbf{-1}}{\boldsymbol{\psi}}}-\mathbf{1}\right]\right)}{3}\right]\right)+.5\right\}^{\alpha^2}$$

**Proof:** the CDF of the unit truncated Lomax generated MBUR distribution is given by

$\int_0^{F(y)} f_{\text{U_Trunc_Lomax}}(t)dt = F_{\text{U_Trunc_Lomax}}\left(F_Y(y)\right)$ so

$u = F_{\text{U_Trunc_Lomax}}\left(F_Y(y)\right)$. Taking the inverse of both sides yields

$$y = \left(F_Y^{-1}\left(\left(F_{\text{U_Trunc_Lomax}}\right)^{-1}(u)\right)\right)$$

**Step 1**: get the inverse of the unit truncated Lomax which is:

$$\left(F_{\text{U_Trunc_Lomax}}\right)^{-1}(u) = \lambda\left[\left(1-\frac{u}{c}\right)^{\frac{-1}{\psi}}-1\right]\ ; c = \left[\frac{(1+\lambda)^{\psi}}{(1+\lambda)^{\psi}-\lambda^{\psi}}\right]$$

**Step 2**: substitute this inverse in the inverse of the MBUR,

$$\left(F_Y^{-1}\left(\left(F_{\text{U_Trunc_Lomax}}\right)^{-1}(u)\right)\right) =$$

$$\boldsymbol{y}_{\boldsymbol{y}_g} = \left\{-.5\left(\cos\left[\frac{\cos^{-1}\left(1-2\lambda\left[\left(\mathbf{1}-\frac{\boldsymbol{u}}{\boldsymbol{c}}\right)^{\frac{-\mathbf{1}}{\boldsymbol{\psi}}}-\mathbf{1}\right]\right)}{3}\right]-\sqrt{3}\,\sin\left[\frac{\cos^{-1}\left(1-2\lambda\left[\left(\mathbf{1}-\frac{\boldsymbol{u}}{\boldsymbol{c}}\right)^{\frac{-\mathbf{1}}{\boldsymbol{\psi}}}-\mathbf{1}\right]\right)}{3}\right]\right)+.5\right\}^{\alpha^2}$$

### 2.2.3 The raw moments

**Theorem:** The $r^{th}$ raw moments are given by the following expectation

$E(y^r) = \int_0^1 y^r \; g_{Y_g}(y)\, dy$ and this expectation depends on the parameters.

**Proof:**

The PDF can be rewritten in a linear series expansion

$$g_{Y_g}(y) = \left[\frac{(1+\lambda)^\psi}{(1+\lambda)^\psi-\lambda^\psi}\right]\left[\left(\frac{\psi}{\lambda}\right)\left(1+\frac{3}{\lambda}(y)^{\frac{2}{\alpha^2}}-\frac{2}{\lambda}(y)^{\frac{3}{\alpha^2}}\right)^{-(\psi+1)}\right]\left[\frac{6}{\alpha^2}(y)^{\frac{2}{\alpha^2}-1}\left(1-(y)^{\frac{1}{\alpha^2}}\right)\right]$$

Using the generalized binomial expansion of the term $\left(1+\frac{3}{\lambda}(y)^{\frac{2}{\alpha^2}}-\frac{2}{\lambda}(y)^{\frac{3}{\alpha^2}}\right)^{-(\psi+1)}$

**Case one**: $0 < \left(\frac{3}{\lambda}(y)^{\frac{2}{\alpha^2}}\left[1-\frac{2}{3}(y)^{\frac{1}{\alpha^2}}\right]\right) < 1$

$$\left(1+\frac{3}{\lambda}(y)^{\frac{2}{\alpha^2}}\left[1-\frac{2}{3}(y)^{\frac{1}{\alpha^2}}\right]\right)^{-(\psi+1)} = \sum_{m=0}^{\infty}\binom{-\psi-1}{m}\left(\frac{3}{\lambda}(y)^{\frac{2}{\alpha^2}}\left[1-\frac{2}{3}(y)^{\frac{1}{\alpha^2}}\right]\right)^m$$

$$\sum_{m=0}^{\infty}\binom{-\psi-1}{m}\left(\frac{3}{\lambda}\right)^m(y)^{\frac{2m}{\alpha^2}}\left[1-\frac{2}{3}(y)^{\frac{1}{\alpha^2}}\right]^m =$$

$$\sum_{m=0}^{\infty}\binom{-\psi-1}{m}\left(\frac{3}{\lambda}\right)^m(y)^{\frac{2m}{\alpha^2}}\sum_{n=0}^{\infty}(-1)^n\binom{m}{n}\left(\frac{2}{3}\right)^n(y)^{\frac{n}{\alpha^2}}$$

$$\sum_{m=0}^{\infty}\sum_{n=0}^{\infty}(-1)^n\binom{-\psi-1}{m}\binom{m}{n}\lambda^{-m}\,(3)^{m-n}\,(2)^n\,(y)^{\frac{2m+n}{\alpha^2}}$$

So $g_{Y_g}(y) = w_{m,n}\,(y)^{\frac{2m+n+2}{\alpha^2}-1}\left(1-(y)^{\frac{1}{\alpha^2}}\right)$ where the

$$w_{m,n} = \left[\frac{(1+\lambda)^\psi}{(1+\lambda)^\psi-\lambda^\psi}\right]\left(\frac{\psi}{\lambda}\right)\frac{6}{\alpha^2}\sum_{m=0}^{\infty}\sum_{n=0}^{\infty}(-1)^n\binom{-\psi-1}{m}\binom{m}{n}\lambda^{-m}\,(3)^{m-n}\,(2)^n$$

By definition: $E(y^r) = \int_0^1 y^r \; g_{Y_g}(y)\, dy$

$$E(y^r) = w_{m,n}\int_0^1\left\{(y)^{\frac{2m+n+r\alpha^2+2}{\alpha^2}-1} - (y)^{\frac{2m+n+r\alpha^2+3}{\alpha^2}-1}\right\}\, dy$$

$$E(y^r) = w_{m,n} \left. \left\{ \frac{(y)^{\frac{2m+n+r\alpha^2+2}{\alpha^2}}}{\frac{2m+n+r\alpha^2+2}{\alpha^2}} - \frac{(y)^{\frac{2m+n+r\alpha^2+3}{\alpha^2}}}{\frac{2m+n+r\alpha^2+3}{\alpha^2}} \right\} \right|_0^1$$

$$E(y^r) = w_{m,n} \left\{ \frac{\alpha^2}{2m+n+r\alpha^2+2} - \frac{\alpha^2}{2m+n+r\alpha^2+3} \right\}$$

$$E(y^r) = \frac{w_{m,n}\,(\alpha^2)}{(2m+n+r\alpha^2+2)(2m+n+r\alpha^2+3)}$$

**Case two**: $\left(\frac{3}{\lambda}(y)^{\frac{2}{\alpha^2}}\left[1-\frac{2}{3}(y)^{\frac{1}{\alpha^2}}\right]\right) > 1$, factor out this $\frac{3}{\lambda}(y)^{\frac{2}{\alpha^2}}\left[1-\frac{2}{3}(y)^{\frac{1}{\alpha^2}}\right]$

$$\left(1+\frac{3}{\lambda}(y)^{\frac{2}{\alpha^2}}-\frac{2}{\lambda}(y)^{\frac{3}{\alpha^2}}\right)^{-(\psi+1)}$$

$$= \left\{\frac{3}{\lambda}(y)^{\frac{2}{\alpha^2}}\left[1-\frac{2}{3}(y)^{\frac{1}{\alpha^2}}\right]\right\}^{-(\psi+1)} \left(\left\{\frac{3}{\lambda}(y)^{\frac{2}{\alpha^2}}\left[1-\frac{2}{3}(y)^{\frac{1}{\alpha^2}}\right]\right\}^{-1}+1\right)^{-(\psi+1)}$$

$$= \left(\frac{3}{\lambda}\right)^{-(\psi+1)} (y)^{\frac{-2\psi}{\alpha^2}-\frac{2}{\alpha^2}} \left[1-\frac{2}{3}(y)^{\frac{1}{\alpha^2}}\right]^{-(\psi+1)} \sum_{k=0}^{\infty} \binom{-(\psi+1)}{k} \left(\frac{3}{\lambda}\right)^k (y)^{\frac{2k}{\alpha^2}} \left[1-\frac{2}{3}(y)^{\frac{1}{\alpha^2}}\right]^{-k}$$

$$= \left(\frac{3}{\lambda}\right)^{-(\psi+1)} (y)^{\frac{-2\psi}{\alpha^2}-\frac{2}{\alpha^2}} \sum_{s=0}^{\infty} (-1)^s \binom{-(\psi+1)}{s} \left(\frac{2}{3}\right)^s (y)^{\frac{s}{\alpha^2}} \sum_{k=0}^{\infty} \binom{-(\psi+1)}{k} \left(\frac{3}{\lambda}\right)^k (y)^{\frac{2k}{\alpha^2}} \sum_{p=0}^{\infty} (-1)^p \binom{-k}{p} \left(\frac{2}{3}\right)^p (y)^{\frac{p}{\alpha^2}}$$

$$= \sum_{s=0}^{\infty} \sum_{k=0}^{\infty} \sum_{p=0}^{\infty} (-1)^{s+p} \binom{-(\psi+1)}{s} \binom{-(\psi+1)}{k} \binom{-k}{p} \left(\frac{3}{\lambda}\right)^{-\psi-1+k} \left(\frac{2}{3}\right)^{s+p} (y)^{\frac{-2\psi+2k+p+s-2}{\alpha^2}}$$

So $g_{Y_g}(y) = w_{s,k,p} \, (y)^{\frac{-2\psi+2k+p+s-2}{\alpha^2}} (y)^{\frac{2}{\alpha^2}-1} \left(1-(y)^{\frac{1}{\alpha^2}}\right)$ where the

$$w_{s,k,p} = \left[\frac{(1+\lambda)^\psi}{(1+\lambda)^\psi-\lambda^\psi}\right] \left(\frac{\psi}{\lambda}\right) \frac{6}{\alpha^2} \sum_{s=0}^{\infty} \sum_{k=0}^{\infty} \sum_{p=0}^{\infty} (-1)^{s+k+p} \binom{-(\psi+1)}{s} \binom{-(\psi+1)}{k} \binom{-k}{p} \left(\frac{3}{\lambda}\right)^{-\psi-1+k} \left(\frac{2}{3}\right)^{s+p}$$

By definition: $E(y^r) = \int_0^1 y^r \; g_{Y_g}(y) \, dy =$

$$E(y^r) = w_{s,k,p} \int_0^1 \left\{ (y)^{\frac{-2\psi+2k+p+s+r\alpha^2-2+2}{\alpha^2}-1} - (y)^{\frac{-2\psi+2k+p+s+r\alpha^2-2+3}{\alpha^2}-1} \right\} \, dy$$

$$E(y^r) = w_{s,k,p} \left. \left\{ \frac{(y)^{\frac{-2\psi-2k+p+s+r\alpha^2}{\alpha^2}}}{\frac{-2\psi+2k+p+s+r\alpha^2}{\alpha^2}} - \frac{(y)^{\frac{-2\psi-2k+p+s+r\alpha^2+1}{\alpha^2}}}{\frac{-2\psi+2k+p+s+r\alpha^2+1}{\alpha^2}} \right\} \right|_0^1$$

$$E(y^r) = w_{s,k,p} \left\{ \frac{\alpha^2}{-2\psi+2k+p+s+r\alpha^2} - \frac{\alpha^2}{-2\psi+2k+p+s+r\alpha^2+1} \right\}$$

$$E(y^r) = \frac{w_{s,k,p}\,(\alpha^2)}{(-2\psi+2k+p+s+r\alpha^2)(-2\psi+2k+p+s+r\alpha^2+1)}$$

Figures (4-6) illustrates the PDF, CDF, and hazard function.

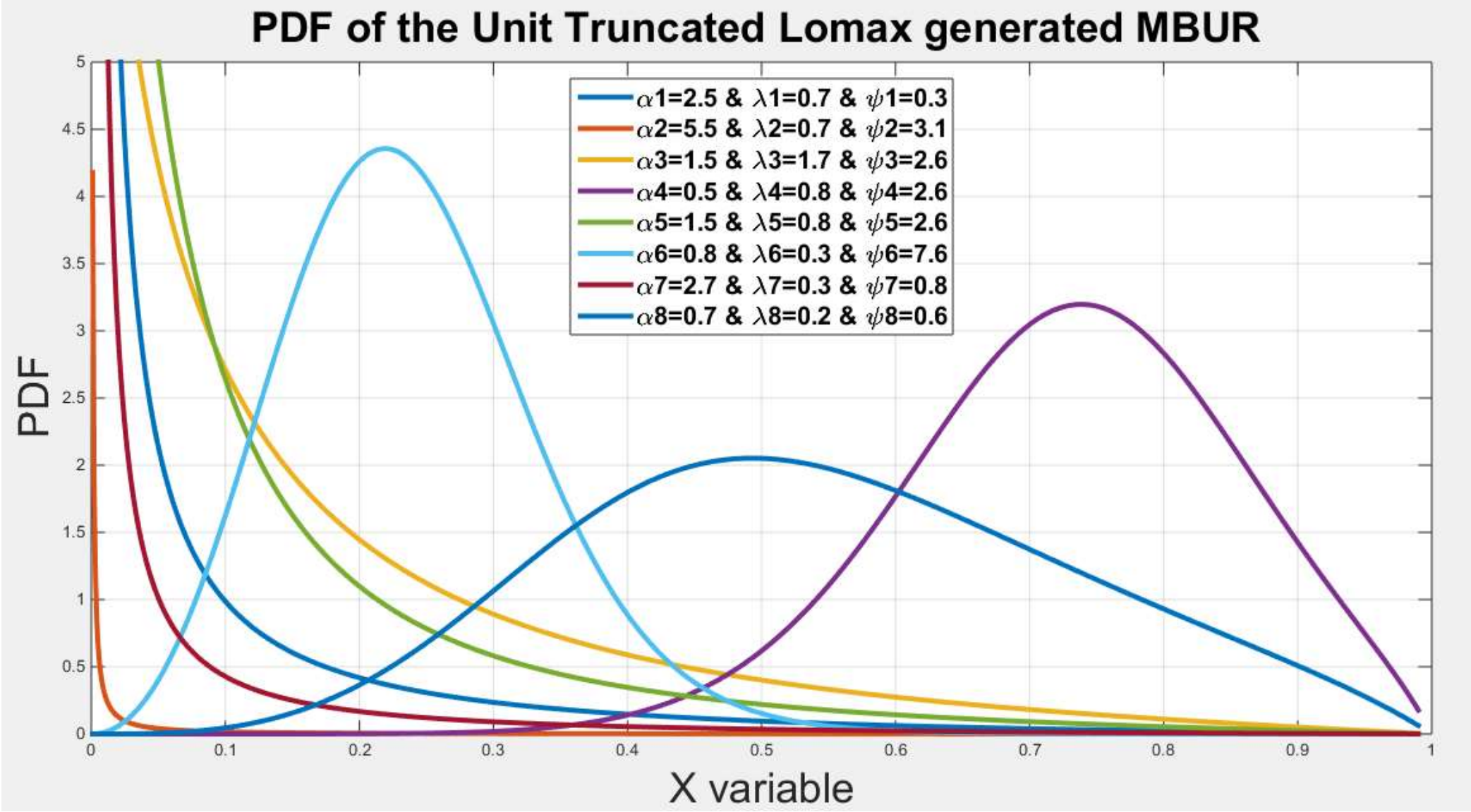

Fig. 4 shows the PDF of the Unit Truncated Lomax generated MBUR distribution. The shapes can be right skewed, left skewed, and decreasing. When the parameters are the first group ( $\alpha = 2.5, \lambda = 0.7, \psi = 0.3$) the pdf is decreasing.

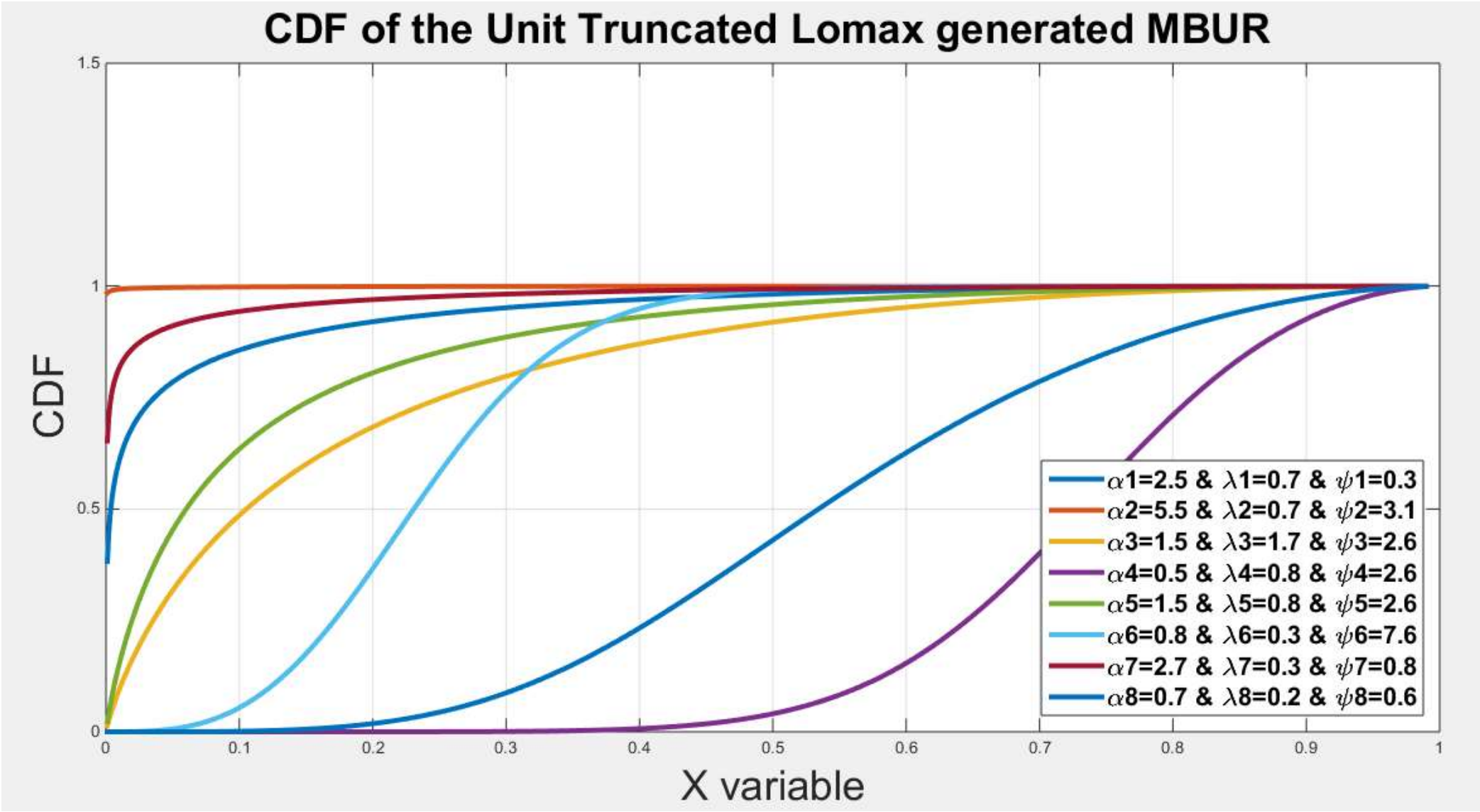

Fig. 5 shows the CDF of the Unit Truncated Lomax generated MBUR distribution. When the parameters are the first group ( $\alpha = 2.5, \lambda = 0.7, \psi = 0.3$) the CDF is third one from above.

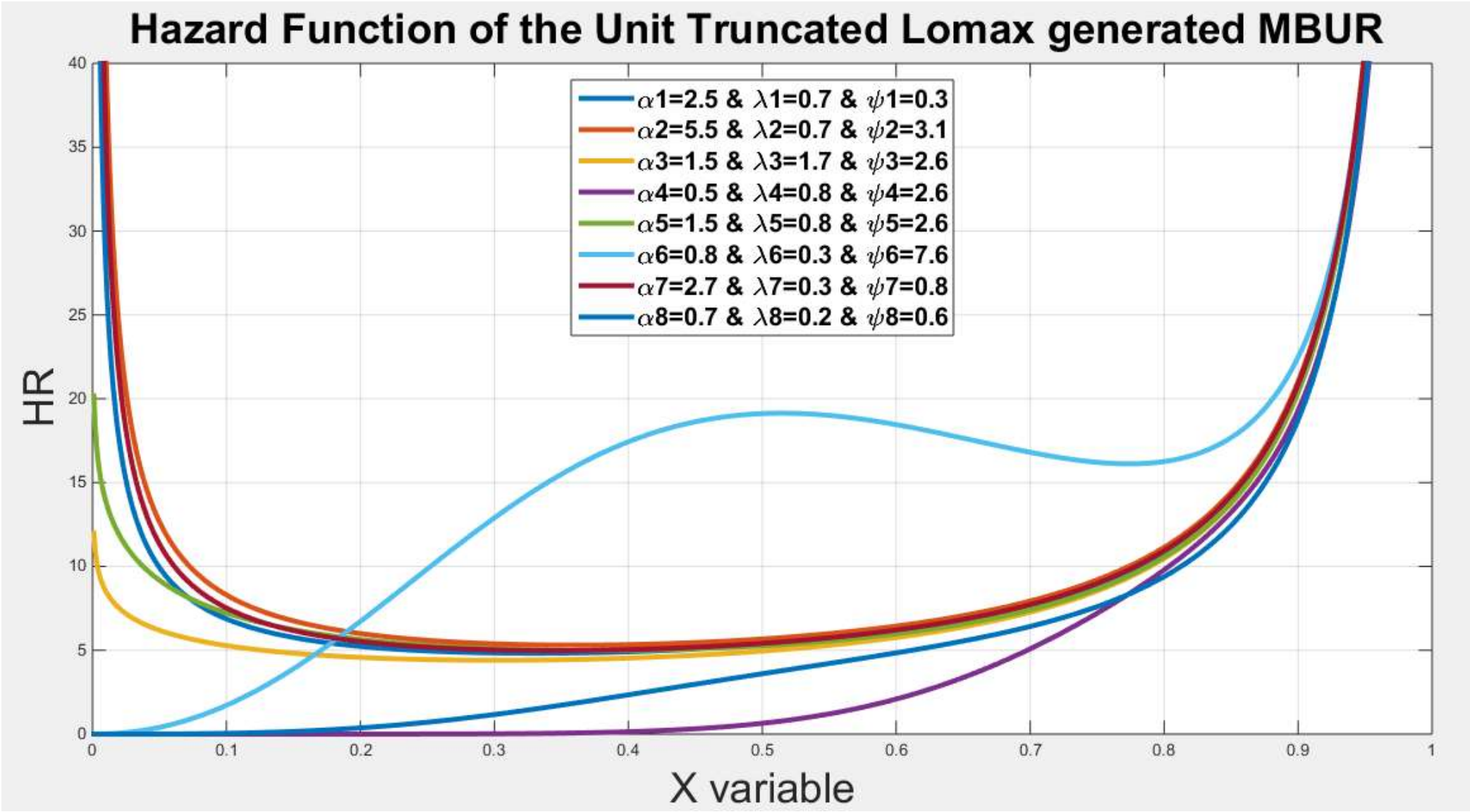

Fig.6 shows the hazard rate of the Unit Truncated Lomax generated MBUR distribution. the shapes can be bathtub, J shape, N shape and increasing. When the parameters are the first group ( $\alpha = 2.5, \lambda = 0.7, \psi = 0.3$) the HR is bathtub.

## Section 3: Real Data Analysis

The dataset is the total milk production in the first birth 107 cows from SINDI race as shown in Table (1). It was discussed by (Gauss Moutinho Cordeiro and Rejane dos Santos Brito 2010). These cows are property of the Carnauba farm located in Brazil.

Table 1: observations of the milk production dataset.

| milk production | | | | | |
|---|---|---|---|---|---|
| 0.4365 | 0.426 | 0.514 | 0.6907 | 0.7471 | 0.2605 |
| 0.6196 | 0.8781 | 0.499 | 0.6058 | 0.6891 | 0.577 |
| 0.5394 | 0.1479 | 0.2356 | 0.6012 | 0.1525 | 0.5483 |
| 0.6927 | 0.7261 | 0.3323 | 0.0671 | 0.2361 | 0.48 |
| 0.5707 | 0.7131 | 0.5853 | 0.6768 | 0.535 | 0.4151 |
| 0.6789 | 0.4576 | 0.3259 | 0.2303 | 0.7687 | 0.4371 |
| 0.3383 | 0.6114 | 0.348 | 0.4564 | 0.7804 | 0.3406 |
| 0.4823 | 0.5912 | 0.5744 | 0.5481 | 0.1131 | 0.729 |
| 0.0168 | 0.5529 | 0.453 | 0.3891 | 0.4752 | 0.3134 |
| 0.3175 | 0.1167 | 0.675 | 0.5113 | 0.5447 | 0.4143 |
| 0.5627 | 0.515 | 0.0776 | 0.3945 | 0.4553 | 0.447 |
| 0.5285 | 0.5232 | 0.6465 | 0.065 | 0.8492 | 0.8147 |
| 0.3627 | 0.3906 | 0.4438 | 0.4612 | 0.3188 | 0.216 |
| 0.6707 | 0.622 | 0.5629 | 0.4675 | 0.6844 | 0.3413 |
| 0.4332 | 0.0854 | 0.3821 | 0.4694 | 0.3635 | 0.4111 |
| 0.5349 | 0.3751 | 0.1546 | 0.4517 | 0.2681 | 0.4049 |
| 0.5553 | 0.5878 | 0.4741 | 0.3598 | 0.7629 | 0.5941 |
| 0.6174 | 0.686 | 0.0609 | 0.6488 | 0.2747 | |

The mean of the observations is 0.4689, the min is 0.0168, the max is 0.8781, the standard deviation is 0.1920, the skewness is -0.3401, the kurtosis is 2.7292, the $25^{th}$ quantile is 0.3509, the median is 0.4741, the $75^{th}$ quantile is 0.5994.

Table 2: the results of analysis of milk production dataset

| | Beta | | Kumaraswamy | | MBUR | Topp-Leone | Unit-Lindley |
|---|---|---|---|---|---|---|---|
| theta | $\hat{\alpha} = 2.4125$ | | $\hat{\alpha} = 2.1949$ | | 1.039 | 2.0802 | 1.2001 |
| | $\hat{\beta} = 2.8297$ | | $\hat{\beta} = 3.4363$ | | | | |
| Variance | 0.0631 | 0.0816 | 0.0495 | 0.1063 | 0.0013 | 0.0404 | 0.0079 |
| | 0.0816 | 0.1643 | 0.1063 | 0.3388 | | | |
| SE(a) | 0.2512 | | 0.2225 | | 0.0361 | 0.2009 | 0.0889 |
| SE(b) | 0.4053 | | 0.5821 | | - | - | - |
| AIC | -43.5545 | | -46.7894 | | -39.3785 | -41.0524 | -48.7609 |
| CAIC | -43.4391 | | -46.6740 | | -39.3404 | -41.0143 | -48.7229 |
| BIC | -38.2088 | | -41.4437 | | -36.7057 | -38.3796 | -46.0881 |
| HQIC | -41.3874 | | -44.6223 | | -38.2949 | -39.9689 | -47.6774 |
| LL | 23.7772 | | 25.3947 | | 20.6892 | 21.5262 | 25.3805 |
| K-S | 0.0816 | | 0.0669 | | 0.1080 | 0.093 | 0.1002 |
| $H_0$ | Fail to reject | | Fail to reject | | Fail to reject | Fail to reject | Fail to reject |
| P-value | 0.3189 | | 0.5372 | | 0.1531 | 0.2473 | 0.1421 |
| determinant | 0.0037 | | 0.0055 | | - | - | - |

Unit Lindley is the best distribution to fit the data, followed by Kumaraswamy, Beta, Topp Leone, and lastly the MBUR distribution. Unit Lindley has the highest negative values of AIC, CAIC, BIC & HQIC, and the highest Log Likelihood value. Table 3 shows that the Generalized Odd Median Based Unit Rayleigh (GOMBUR 1 & 2) increases the Log-Likelihood value compared to that obtained from fitting the MBUR. The generalization increases the negativity of the AIC, CAIC, BIC, & HQIC, lowers the KS, and increases Log-Likelihood value. While the Unit Lindley is the best to fit the data, MBUR is the worst to fit the data. However, generalization enhances the MBUR capability for fitting the data to approach the level of the Beta distribution fitting the data. The Generalized Odd Median Based Unit Rayleigh was previously discussed by the author (Attia 2025). Figure 7 shows the fitted CDF versus the empirical CDF for the discussed distributions. Figure 8 shows the fitted PDF.

Table 3: the results of analysis of the milk production dataset, using the Generalized Odd Median Based Unit analysis (GOMBUR) type I and type II

| | GOMBUR-1 | | GOMBUR-2 | |
|---|---|---|---|---|
| theta | $\hat{n} = 1.7903$ | | $\hat{n} = 4.5807$ | |
| | $\hat{\alpha} = 1.0644$ | | $\hat{\alpha} = 1.0664$ | |
| Variance | 0.1327 | 0.0031 | 0.531 | 0.0061 |
| | 0.0031 | 0.0011 | 0.0061 | 0.0011 |
| SE(n) | 0.3643 | | 0.7287 | |
| SE(a) | 0.0332 | | 0.0332 | |
| AIC | -43.262 | | -43.262 | |
| CAIC | -43.1466 | | -43.1466 | |
| BIC | -37.9163 | | -37.9163 | |
| HQIC | -41.0949 | | -41.0949 | |
| LL | 23..631 | | 23..631 | |
| K-S Value | 0.0803 | | 0.0803 | |
| $H_0$ | Fail to reject | | Fail to reject | |
| P-value | 0.3366 | | 0.3366 | |
| Determinant | 0.00013161 | | 0.00052642 | |

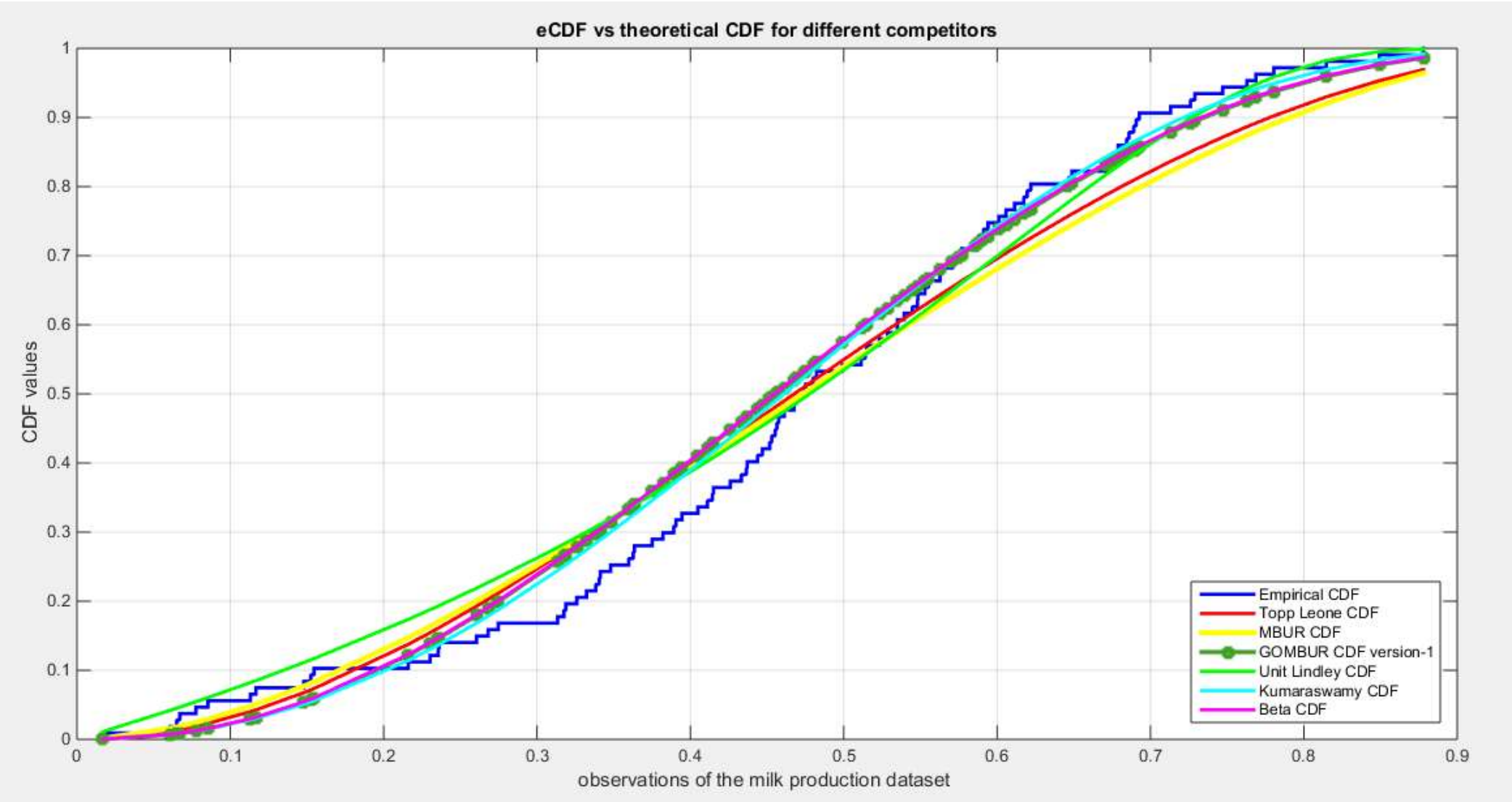

Fig. 7 shows the eCDF and the fitted CDF for the distributions.

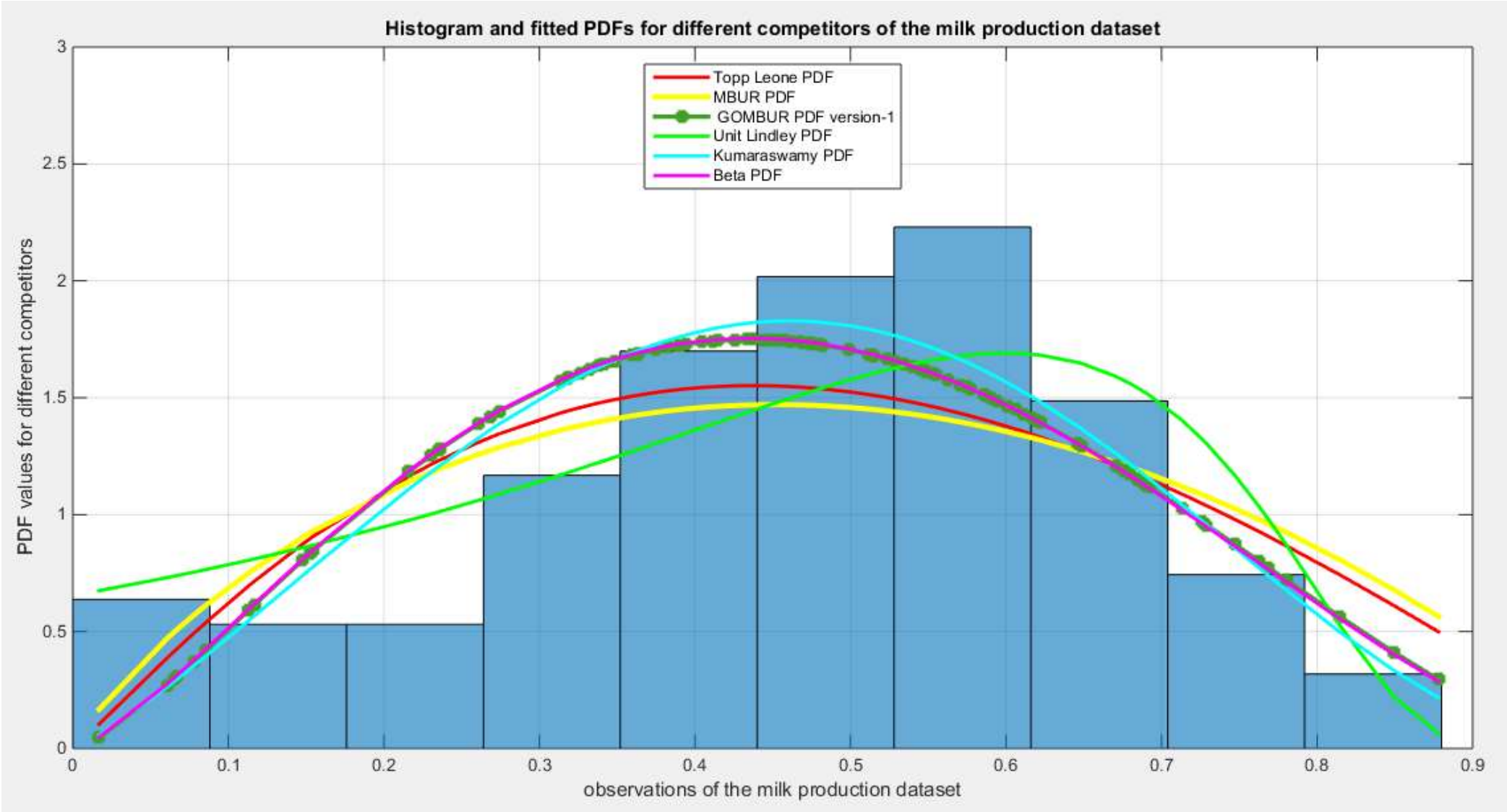

Fig. 8 shows the fitted PDF of the distributions.

Table 4 illustrates the estimated parameters values for the Topp Leone generated MBUR (TL-G MBUR) and the Unit Truncated Lomax generated MBUR (UTLomax-G MBUR). Both distributions fit the data well. The Log Likelihood value obtained after fitting (TL-G MBUR) is better than that of (UTLomax-G MBUR). It is nearly 26 versus 21. Moreover, the AIC, CAIC, BIC, and HQIC resulting from fitting (TL-G MBUR) are better than those of (UTLomax-G MBUR). Furthermore, the Log Likelihood, AIC, CAIC, BIC, and HQIC obtained after fitting the (TL-G MBUR) are better than those gained after fitting the GOMBUR type1 and 2. This analysis shows that the best results obtained from generalization are those of (TL-G MBUR), followed by the GOMBUR (type I & II) and lastly the (UTLomax-G MBUR).

Although the Log Likelihood obtained from fitting the (UTLomax-G MBUR) is approximately equal to that obtained from fitting the Topp Leone distribution, the penalty of the 3 parameters is obvious in the values of AIC, CAIC, BIC, and HQIC. This leads to less negative values of the AIC, CAIC, BIC, and HQIC calculated from fitting the (UTLomax-G MBUR).

The addition of more than one parameter via different techniques improves the fitness of the parent distribution (MBUR) to the data. However, there is a trade-off between improving the fitness and the Log Likelihood and the penalty paid by the number of the parameters when calculating the AIC and BIC.

Figure 9 and figure 10 show the fitted PDF and CDF of both (TL-G MBUR) and (UTLomax-G MBUR).

Table 4: The results of the Topp Leone-generated MBUR and Unit Truncated Lomax-generated MBUR fitting the milk production dataset.

| | Topp Leone generated MBUR | | Unit Truncated Lomax generated MBUR | | |
|---|---|---|---|---|---|
| theta | $\hat{\alpha} = 0.7158,\ SE = 0.0695$ | | $\hat{\alpha} = 0.9297,\ SE = 36.6$ | | |
| | $\hat{\theta} = 0.4906,\ SE = 0.1392$ | | $\hat{\lambda} = 126.2632,\ SE = 200.8$ | | |
| | | | $\hat{\psi} = 146.46,\ SE = 2e-11$ | | |
| Variance | 0.0048 | 0.0091 | 1339.2 | 2514.3 | -9e-17 |
| | 0.0091 | 0.0194 | 2514.3 | 40329 | -2e-16 |
| | | | -9e-17 | -2e-16 | 3e-22 |
| AIC | -48.7958 | | -36.1419 | | |
| CAIC | -48.6804 | | -35.9089 | | |
| BIC | -43.4501 | | -28.1234 | | |
| HQIC | -46.6287 | | -32.8913 | | |
| LL | 26.3979 | | 21.0709 | | |
| K-S Value | 0.0820 | | 0.0615 | | |
| $H_0$ | Fail to reject | | Fail to reject | | |
| P-value | 0.4444 | | 0.3120 | | |
| Determinant | 1e-5 | | 1.4e-14 | | |
| Correlation matrix | 1 | 0.9439 | 1 | 0.3421 | -1.5e-7 |
| | 0.9439 | 1 | 0.3421 | 1 | -5e-8 |
| | | | -1.5e-7 | -5e-8 | 1 |

# Section 4: Conclusion and Future Work

The generated family is a famous technique to implant more parameters to the distribution in attempt to improve the data fitness of the parent distribution. In this work, the author used two different generating families, first; the Topp Leone generated family and second; the Unit Truncated Lomax generating family. To the best of the author knowledge, the unit truncated Lomax family was not discussed in the literatures. The fitting of the first family to the milk production dataset was better than that of the second family. Both families fit the dataset better than the parent distribution (MBUR). Beta generated and kumaraswamy generated family are to be considered for future work.

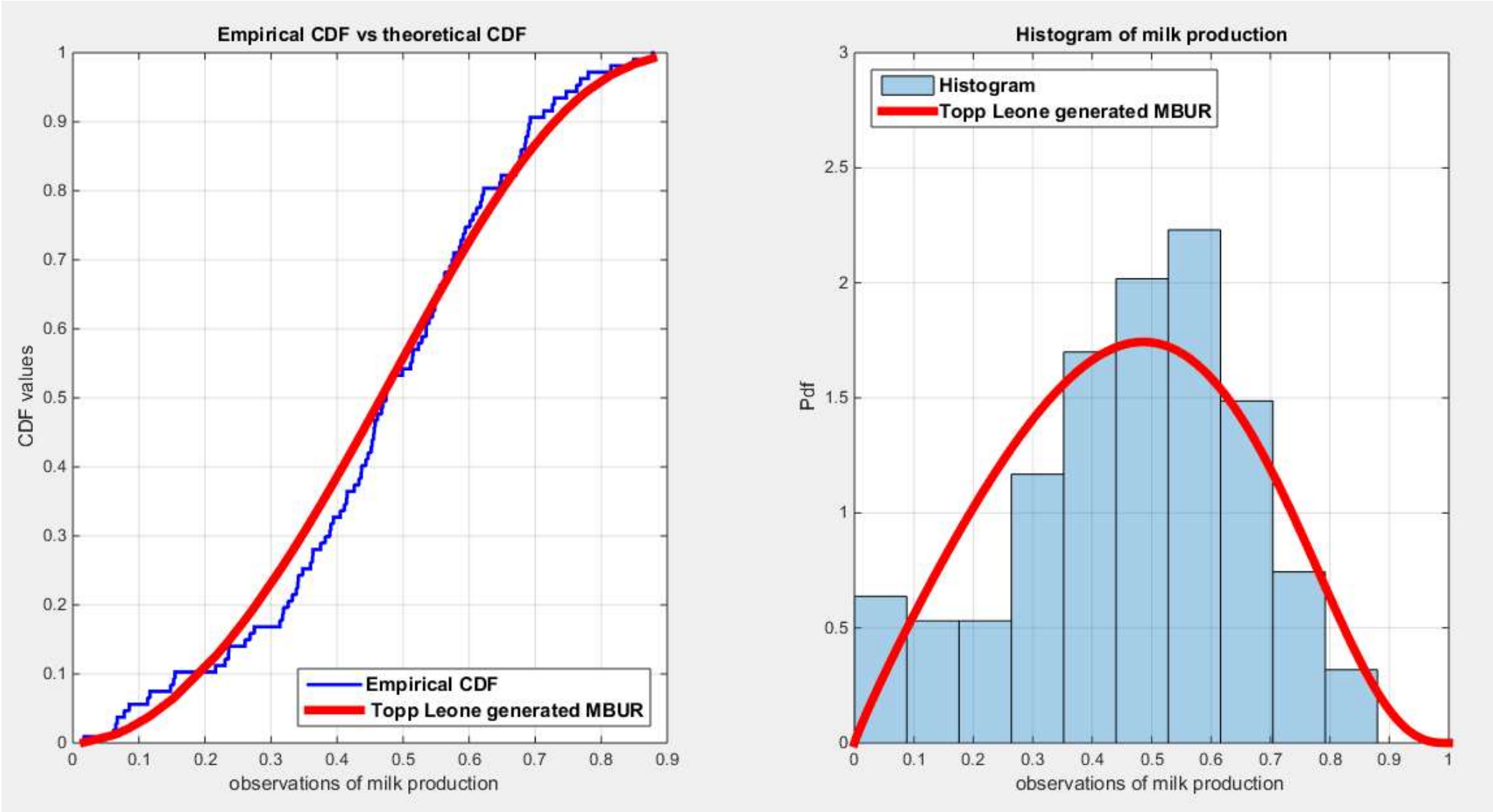

Fig. 9 shows that the Topp Leone generated MBUR fits the milk production data. On the right is the fitted PDF and on the left is the fitted CDF vs the empirical CDF.

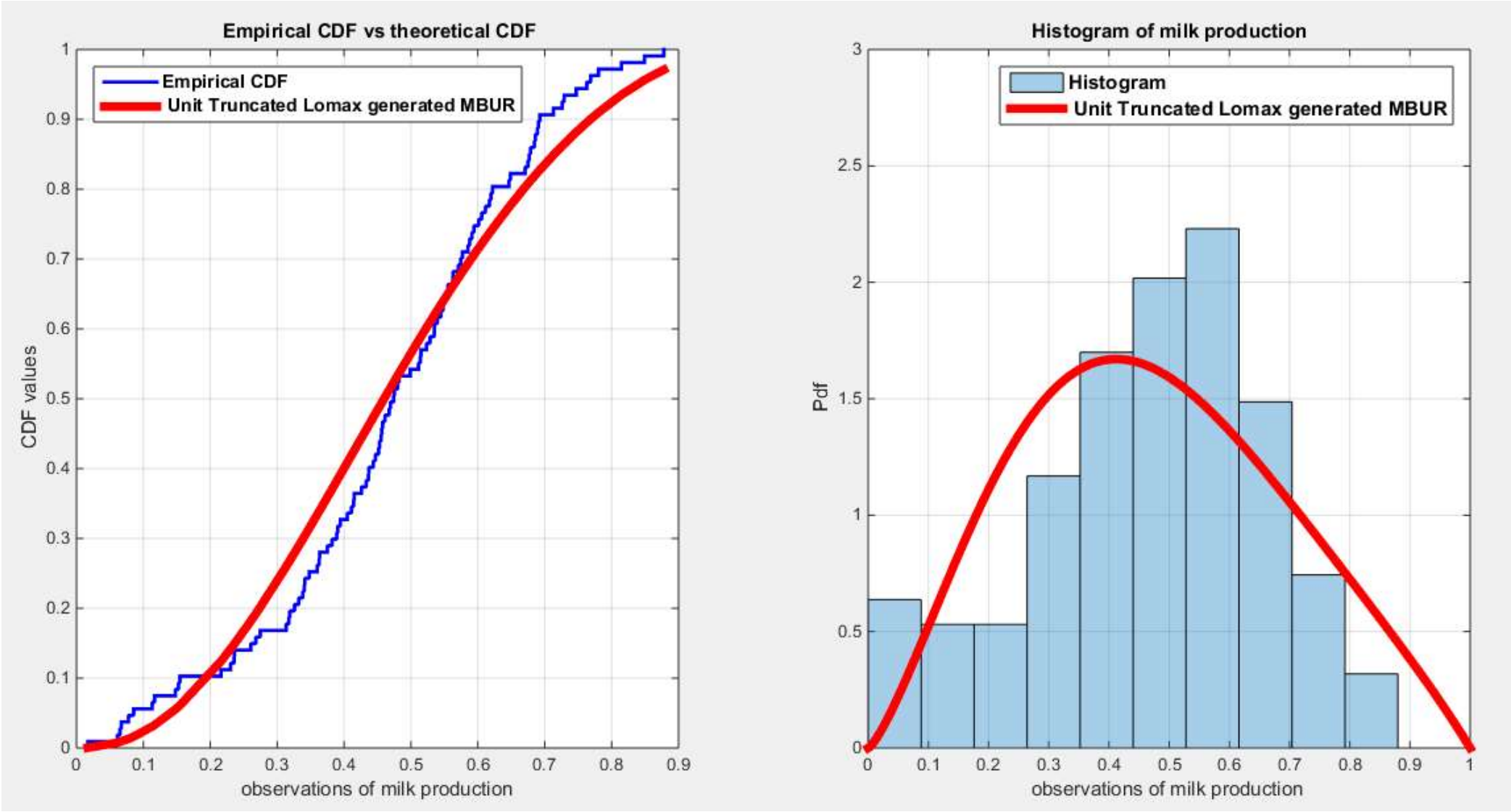

Fig. 10 shows that the Unit Truncated Lomax generated MBUR fits the milk production data. On the right is the fitted PDF and on the left is the fitted CDF vs the empirical CDF.

## Declarations:

**Ethics approval and consent to participate**

Not applicable.

**Consent for publication**

Not applicable

**Availability of data and material**

Not applicable. Data sharing not applicable to this article as no datasets were generated or analyzed during the current study.

**Competing interests**

The author declares no competing interests of any type.

**Funding**

No funding resource. No funding roles in the design of the study and collection, analysis, and interpretation of data and in writing the manuscript are declared

**Authors’ contribution**
AI (Attia Iman) carried the conceptualization by formulating the goals, aims of the research article, formal analysis by applying the statistical, mathematical and computational techniques to synthesize and analyze the hypothetical data, carried the methodology by creating the model, software programming and implementation, supervision, writing, drafting, editing, preparation, and creation of the presenting work.

**Acknowledgement**
Not applicable